\documentclass[%
 reprint,
superscriptaddress,
 amsmath,amssymb,amsfonts,
aps,
prl,
]{revtex4-2}

\usepackage{graphicx}
\usepackage{dcolumn}
\usepackage{bm}
\usepackage{hyperref}
\usepackage{enumitem}

\usepackage[caption=false]{subfig}
\usepackage{multirow}
\usepackage{graphicx}
\usepackage{dcolumn}
\usepackage{bm}
\usepackage{threeparttable}
\usepackage{color}
\usepackage[dvipsnames]{xcolor}
\usepackage{chemformula}
\usepackage{xspace}
\usepackage{orcidlink}
\usepackage{amsmath}
\usepackage{amssymb}
\usepackage{amsfonts}
\usepackage{calrsfs}
\usepackage{ulem}
\usepackage{tabularx}

\usepackage{xr-hyper}
\begin{document}

\preprint{APS/123-QED}

\title{Antiferromagnetic Switching through Hysteretic Domain-Wall Motion}

\author{N. E. Khokhlov\,\orcidlink{0000-0001-7360-1163}}
 \email{n.e.khokhlov@gmail.com}
\affiliation{Radboud University Nijmegen, Institute for Molecules and Materials, 6525 AJ Nijmegen, The Netherlands}%
\author{A. G. Buzdakov\,\orcidlink{0000-0002-7264-314X}}
\affiliation{Istituto Italiano di Tecnologia, Via Morego 30, 16163 Genova, Italy}
\author{T. T. Gareev\,\orcidlink{0000-0002-1678-2444}}
\affiliation{Radboud University Nijmegen, Institute for Molecules and Materials, 6525 AJ Nijmegen, The Netherlands}
\author{S. Artyukhin\,\orcidlink{0000-0001-6996-6880}}
\affiliation{Istituto Italiano di Tecnologia, Via Morego 30, 16163 Genova, Italy}
\author{A. K. Zvezdin\,\orcidlink{0000-0002-6039-780X}}
\affiliation{Prokhorov General Physics Institute, Russian Academy of Sciences, 119991, Moscow, Russia}
\affiliation{Lebedev Physical Institute, Russian Academy of Sciences, 119991, Moscow, Russia}
\affiliation{OOO New Spintronic Technologies, 121205, Moscow, Russia}
\author{A. V. Kimel\,\orcidlink{0000-0002-0709-042X}}
\affiliation{Radboud University Nijmegen, Institute for Molecules and Materials, 6525 AJ Nijmegen, The Netherlands}

\date{\today}

\begin{abstract}
The voltage-controlled motion of a single 180$^\circ$ antiferromagnetic domain wall in Cr$_2$O$_3$ under an applied magnetic field is shown to exhibit discontinuities and hysteresis. By modeling the antiferromagnetic domain wall as a membrane, we demonstrate that magnetic stiffness produces the discontinuous jump and an intrinsic displacement hysteresis, whereas structural pinning broadens the hysteresis loop and stabilizes the displaced state at zero voltage.
Our work thus establishes an experimentally validated quantitative theoretical framework for describing information-writing processes in antiferromagnetic data storage media.
\end{abstract}

\maketitle

\textit{Introduction.}
Antiferromagnets are seen to be promising materials for the future spintronic, magnonic, and memory devices  \cite{jungwirth2016antiferromagnetic,baltz2018antiferromagnetic,Kanj_SciAdv2023}, where information is stored in the orientation of the antiferromagnetic  (AFM) N\'eel vector $\mathbf{L}$.
Electrical currents and external fields provide several routes to controlling  the antiferromagnetic  N\'eel vector, including current-induced switching and theoretically predicted high-speed domain wall (DW) motion \cite{Wadley2016,Gomonay_2016,Shiino2016, takeuchi2025electrical,Justin_SwitchingPRMat2026}.
Direct imaging experiments have further established magnetoelectrically driven  AFM DW motion and eventually a switching of the antiferromagnet between stable states upon expansion (contraction) of the AFM domains with more (less) energetically favorable orientation of the N\'eel vector   \cite{Shiratsuchi_APL2018,Shen_LowPressureDrive_APL2022, Sato_MnTiO3_PhysRevB2022,Kimura_BiCuO_NatCommun2022, Moromizato_BaCu2Si2O7_PRL2024}.
None of these studies quantitatively relate the complete displacement trajectory of an individual pinned AFM DW to its underlying energy landscape.  It remains unclear how the external driving force, intrinsic wall mechanics, and structural disorder together determine the local switching of  AFM order. As a result, our understanding of these processes in real materials remains predominantly empirical, with limited guidance from theory.

In this Letter, we spatially resolve the motion of an individual 180$^\circ$ AFM DW in single-crystal Cr$_2$O$_3$, controlled by the tip voltage under a fixed magnetic bias.
As the wall moves, it locally reverses the N\'eel vector by replacing one domain with its time-reversed counterpart.
The wall exhibits a displacement hysteresis loop, undergoes an abrupt jump between two spatially separated configurations, and remains displaced after the voltage is removed.
Our theoretical model identifies membrane-like DW bistability, rather than defect-induced depinning, as the origin of the jump.
The membrane mechanics follows from the magnetic stiffness of the wall and is consistent with the elastic behavior previously observed for AFM DWs in Cr$_2$O$_3$ \cite{hedrich2021nanoscale}.
Quantitative agreement between the modeled and measured hysteresis loops additionally requires structural pinning, represented in the model phenomenologically by a dry-friction threshold.
These results show how the magnetic elasticity of the wall and structural pinning together determine the hysteretic and discontinuous motion of individual AFM DWs.

\begin{figure*}
\includegraphics[width=1.5\columnwidth]{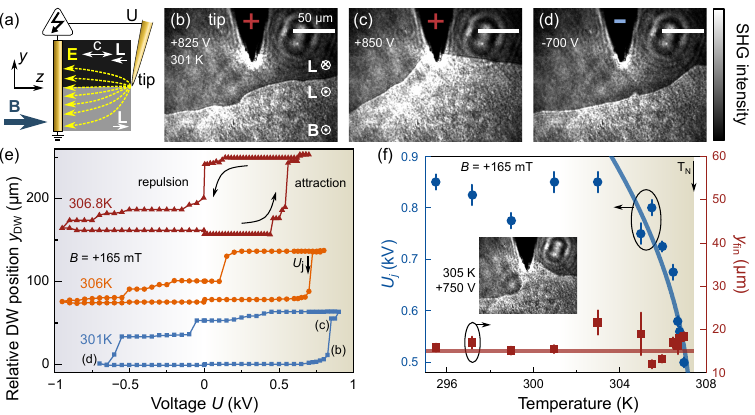}
\caption{Hysteretic motion of an individual AFM domain wall.
(a) Schematic side view of the experimental configuration with an AFM Cr$_2$O$_3$ crystal in a two-domain state. A voltage $U$ is applied between a sharp BeCu tip in contact with the sample surface and the grounded back electrode, generating a spatially inhomogeneous electric field $\mathbf{E}$. A uniform magnetic field $\mathbf{B}$ is applied normal to the sample surface along the crystallographic $c$ axis.
(b--d) SHG snapshots of the AFM domains at $U=+825$, $+850$, and $-700$~V, respectively, showing attraction toward the tip before and after the main jump and repulsion from the tip. The sample temperature is 301~K and $B=+165$~mT. Scale bar, 50~$\mu$m.
(e) Relative DW position $y_{\mathrm{DW}}$ as a function of the applied tip voltage $U$ at different temperatures, averaged over two cycles. $U_{\mathrm{j}}$ marks the threshold voltage of the main discontinuous jump toward the tip. Letters (b--d) indicate the points corresponding to panels (b--d), respectively.
(f) Jump voltage $U_{\mathrm j}$ (circles) and post-jump tip--DW distance $y_{\mathrm{fin}}$ (squares) versus temperature. The solid lines show model-based fits. For fixed $T_{\mathrm N}=307.3$~K, the data at $T\geq303$~K are fitted to $U_{\mathrm j}=a(T_{\mathrm N}-T)^n+U_0$, with the exponent fixed at the theoretically expected value $n=0.52$ [Eq.~\eqref{eq:jump_voltage}], yielding $U_0=(392\pm40)$~V. The post-jump distance is fitted by a temperature-independent constant, $y_{\mathrm{fin}}=(15.0\pm0.4)~\mu$m [Supplemental Eq.~(S14) \cite{Supplemental_Materials}].
The uncertainties are standard errors of the fits.
Inset: flat-field-corrected SHG image of the post-jump AFM DW profile at $T=305$~K and $U=+750$~V.
}
\label{fig:experiment_results}
\centering
\end{figure*}

\textit{Experimental method.}
We studied a plate-shaped, $c$-cut Cr$_2$O$_3$ single crystal with dimensions of $5\times5\times0.5$~mm$^3$.
A voltage $U$ was applied between a nonmagnetic BeCu tip with a nominal apex radius of 5~$\mu$m and a grounded back electrode, while a uniform magnetic field $B=165$~mT was applied along the crystallographic $c$ axis [Fig.~\ref{fig:experiment_results}(a)].

We imaged the AFM domains by second-harmonic-generation (SHG) microscopy, a well-established method for distinguishing regions with time-reversed AFM states, $\mathbf L\parallel\pm\mathbf c$, in Cr$_2$O$_3$ \cite{fiebig1995domain,Fiebig_PRL1994}.
Circularly polarized 1200-nm laser pulses produced different SHG intensities in the two domain states, which appeared as bright and dark regions [Fig.~\ref{fig:experiment_results}(b--d)].
Because the effective SHG probing depth is limited to a few micrometers \cite{Satoh_PRB2007}, the images reveal the near-surface trace of the bulk DW.
The SHG contrast vanished above the N\'eel temperature $T_{\mathrm N}=307.3$~K, where the sample enters the paramagnetic state \cite{hedrich2021nanoscale,fiebig1995domain,du2023topological}.
Imaging of both opposite crystal faces revealed a single DW on each face, consistent with a two-domain state extending through the sample thickness.
Details of the experimental procedure are provided in Supplemental Sec.~I \cite{Supplemental_Materials}.

\textit{Hysteresis in AFM domain-wall motion.}
The simultaneous application of electric and magnetic fields drives the DW below the N\'eel  temperature   $T<T_{\mathrm{N}}$ [Fig.~\ref{fig:experiment_results}(b--d)], similar to previous observations in several magnetoelectric (ME) antiferromagnets~\cite{Sato_MnTiO3_PhysRevB2022, Shen_LowPressureDrive_APL2022, Shiratsuchi_APL2018, Moromizato_BaCu2Si2O7_PRL2024, Kimura_PbTCPO_CommMat2020, Kimura_BiCuO_NatCommun2022}.
At a fixed magnetic field, the polarity of the applied tip voltage $U$ determined whether the DW moved toward or away from the tip.
For most DW segments across the crystal, displacement away from the tip was irreversible within the accessible voltage range; i.e., reversing the voltage did not return the DW to its initial position.
We therefore selected a DW segment pinned between two defects that responded reproducibly during repeated voltage cycles [Fig.~\ref{fig:experiment_results}(c,d)].
We characterize its motion by the relative DW position $y_{\mathrm{DW}}$, with the positive direction chosen toward the tip.
Because the tip remained fixed relative to the crystal, the same relative coordinate $y_{\mathrm{DW}}$ was used for all temperature sweeps; its absolute origin is arbitrary.
The selected segment behaved as an elastic line with fixed endpoints and exhibited hysteretic motion upon voltage cycling [Fig.~\ref{fig:experiment_results}(e)].

When the tip was positioned within the dark domain and $B>0$, a positive voltage attracted the DW toward the tip and expanded the bright domain [Fig.~\ref{fig:experiment_results}(b,c)], whereas a negative voltage repelled the DW and expanded the dark domain [Fig.~\ref{fig:experiment_results}(d)].
Reversing either the voltage or the magnetic-field polarity reversed the favored domain.
Measurements with the tip positioned on either side of the DW further showed that the expanding domain was determined by the sign of $\mathbf{E}\cdot\mathbf{B}$, independently of the side from which the tip acted (Fig.~\ref{fig:Apdx_sameOrien_minusB} in Appendix~\ref{appendix:symmetryDWmotion}).
This symmetry identifies the bulk linear magnetoelectric pressure $p\propto-\mathbf{E}\cdot\mathbf{B}$ as the origin of the dominant driving force \cite{LandauLifshitzECM1960,Parthasarathy_PRApp2019}.

\begin{figure*}[t]
\centering
\includegraphics[width=1.5\columnwidth]{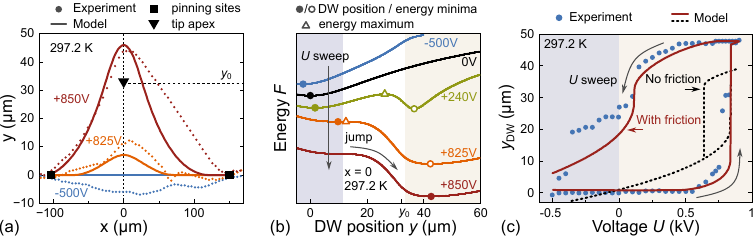}
\caption{Model and experiment at 297.2~K: domain-wall profiles, energy landscape, and hysteresis loop.
(a) Wall profiles at $U=-500$, $+825$, and $+850$~V on the sweep up: DW profiles extracted from the SHG images (circles) and the model with dry friction $p_c=3$~Pa (lines). The triangle marks the tip apex at $(0,y_0)$, the squares mark the pinning sites at $(x_L,0)$ and $(x_R,0)$, with $y_0=32~\mu$m, $x_L=-107~\mu$m, and $x_R=+152~\mu$m, and $y=0$ is the undisplaced wall.
(b) Energy $F$ of the tent approximation, Supplemental Eq.~(S10), as a function of the wall position $y(0)$ along the line $x=0$ passing through the tip, for several values of $U$. Circles mark the energy minima; filled circles mark the minima followed during the increasing-voltage sweep, and triangles mark the intervening maximum. The minima have nearly equal energies at $U=240$~V. Between 825 and 850~V, the occupied minimum merges with the maximum, and the wall jumps toward the tip; this jump fixes the voltage scale in the model. $F$ is in units of $\sigma z_0$ per unit depth; the energy axis shows $F_0\,{\rm sgn}(F)\ln(1+|F|/F_0)$ with $F_0=0.45$, and the curves are offset vertically.
(c) Hysteresis loop: measured relative DW position $y_{\mathrm{DW}}$ (symbols) and calculated wall position $y(0)$ with dry friction $p_c=3$~Pa (solid line) and without friction, $p_c=0$ (dashed line). A constant offset is applied to align the calculated and measured undisplaced configurations. Curved arrows show the $U$ sweep directions.}
\label{fig:one_two_solutions}
\end{figure*}

The DW position $y_{\mathrm{DW}}$ exhibits asymmetric hysteresis upon voltage cycling [Fig.~\ref{fig:experiment_results}(e)].
On the attractive branch at $U>0$, the DW undergoes the main discontinuous jump at a temperature-dependent threshold voltage $U_{\mathrm{j}}\geq0.5$~kV, along with several smaller steps.
As the temperature increases and approaches $T_{\mathrm{N}}$, $U_{\mathrm{j}}$ decreases rapidly.
Despite this strong temperature dependence, the post-jump distance between the DW and the tip apex, $y_{\mathrm{fin}}$, remains nearly unchanged [Fig.~\ref{fig:experiment_results}(f)]. 
The coexistence of a discontinuous jump, displacement hysteresis, and a nearly temperature-independent post-jump position calls for a model that connects the wall trajectory to its underlying energy landscape.

\textit{Elastic model of DW bistability.}
We describe the wall as a surface $y=q(x,z)$, where $q$ is its local displacement toward the tip, $x$ runs along the undisplaced wall, and $z\parallel c$ is normal to the sample surface.
Because the voltage is varied slowly, the wall stays in equilibrium, and its equation of motion \cite{ZvezdinMukhin1985,Tveten_PRL2013,Nakane_JPSJ2021} reduces to a balance between the magnetoelectric pressure $p$, which pushes the wall, and the DW tension $\sigma$, which resists bending:
\begin{equation}
    \sigma\kappa=-p,
\label{eq:Laplace}
\end{equation}
where $\kappa$ is the curvature of the wall, $\kappa\simeq\partial^2q/\partial x^2+\partial^2q/\partial z^2$ for small slopes.
It is negative where the wall bulges toward the tip.
Equation~\eqref{eq:Laplace} follows from the magnetic properties of the DW (Supplemental Sec.~III \cite{Supplemental_Materials}), but it is the same Young--Laplace equation that describes a soap film or a stretched membrane under pressure.
This membrane description is also consistent with previous observations of the elastic behavior of AFM DWs in Cr$_2$O$_3$ \cite{hedrich2021nanoscale}.

The membrane tension is magnetic in origin.
A DW costs an energy $\sigma=4\sqrt{AK}$ per unit area, where $A$ is the exchange stiffness and $K$ is the uniaxial anisotropy constant, so bending, which increases the wall area, costs energy. 
In our geometry, the magnetic field $H_z=B/\mu_0$ is parallel to the $c$ axis, so that the magnetoelectric energy density is $-\alpha_{zz}E_zH_z$, where $E_z$ is the component of the electric field of the tip along the same axis, $\mu_0$ is the vacuum permeability, and $\alpha_{zz}$ is the magnetoelectric coefficient of Cr$_2$O$_3$ for fields along $c$. 
Because $\alpha_{zz}$ has opposite signs in the two time-reversed domains, the fields favor one of them. The resulting energy difference acts on the wall as the pressure $p=-2\alpha_{zz}E_zH_z$, where $\alpha_{zz}$ refers to the domain under the tip and positive $p$ pushes the wall toward the tip.

At low voltages, the DW is only weakly deflected toward the tip because its magnetic tension resists the pressure.
The gradual deformation alone, however, does not explain the abrupt jump observed at higher voltage.
To determine its origin, we calculate the full three-dimensional wall shape and the corresponding energy landscape.
We represent the voltage-biased tip by an effective point charge whose electric field generates a pressure $p$ that varies both along the wall and through the crystal depth [Supplemental Sec.~III \cite{Supplemental_Materials}].
The DW is thus treated as a three-dimensional elastic membrane, and its calculated surface trace is compared with the profile observed by SHG microscopy [Fig.~\ref{fig:one_two_solutions}(a)].

In a range of voltages, the calculation gives two stable shapes of the wall, i.e., two minima of its energy. Figure~\ref{fig:one_two_solutions}(b) illustrates them with the tent approximation, in which the wall is replaced by two straight segments (Supplemental Sec.~(IV) \cite{Supplemental_Materials}).
The minima correspond to an ``uncaptured'' configuration, in which the wall remains on its initial side of the tip, and a ``trapped'' configuration, in which it has crossed the tip position.
The two minima are separated by an energy barrier, making the wall bistable.
The bistability arises because the pressure is localized. In particular, the force exerted by the tip grows as the wall approaches it and decays once the wall has passed it, whereas the restoring tension increases steadily with the displacement.
As the voltage increases, the barrier becomes lower and disappears at $U_\mathrm{j}$: the uncaptured state no longer exists, and the wall jumps to the trapped one.
When the voltage is then decreased, the wall stays trapped well below $U_\mathrm{j}$; this displacement hysteresis is intrinsic, i.e., it does not require pinning [Fig.~\ref{fig:one_two_solutions}(b,c)].
Therefore, the main jump and the intrinsic displacement hysteresis originate from membrane-like DW bistability.

After calibrating the model voltage scale to the measured $U_{\mathrm j}$, the calculated wall profiles and hysteresis loops can be compared directly with the experimental data [Fig.~\ref{fig:one_two_solutions}(a,c); Supplemental \cite{Supplemental_Materials}].
The position of the wall after the jump is set mostly by geometry.
In the tent approximation, the wall lands at $y(0)\simeq4y_0/3$, i.e., at a distance $y_{\mathrm{fin}}\simeq y_0/3$ beyond the tip (Supplemental \cite{Supplemental_Materials}).
Here, $y(0)$ is the wall position on the line through the tip and $y_0$ is the initial tip--DW distance [Fig.~\ref{fig:one_two_solutions}(a)].
Thus, the jump voltage is controlled by the balance between the temperature-dependent DW tension and the magnetoelectric pressure, whereas the post-jump position is determined mainly by the temperature-independent initial tip--DW distance $y_0$.
This explains why $U_{\mathrm j}$ varies strongly with temperature while $y_{\mathrm{fin}}$ remains nearly constant [Fig.~\ref{fig:experiment_results}(f)].

Without pinning, however, the model gives a substantially narrower loop than the measured one [dashed line in Fig.~\ref{fig:one_two_solutions}(c)] and does not reproduce the observed retention at zero voltage.
To account for these discrepancies, we describe the combined effect of many weak defects as dry friction \cite{Chauve_Creep_PRB2000}: a part of the wall moves only where the net pressure on it exceeds a threshold $p_c$.
Including this threshold allows the model to reproduce the measured loop width and the retention of the displaced state at zero voltage [Fig.~\ref{fig:one_two_solutions}(c)].
Thus, membrane-like bistability produces the main jump, whereas structural pinning controls the quantitative loop width and retention.
The same force balance also determines how the jump threshold changes with the magnetic properties of the wall.

Because the driving pressure is proportional to $\alpha_{zz}UH_z$ and the restoring force to the DW tension $\sigma$, the jump voltage at a fixed magnetic field and geometry scales as
\begin{equation}
    U_{\mathrm j}\propto\frac{\sigma}{\alpha_{zz}}.
    \label{eq:jump_voltage}
\end{equation}
A derivation is given in Supplemental  \cite{Supplemental_Materials}.
Equation~\eqref{eq:jump_voltage} predicts that $U_{\mathrm j}$ decreases as $T$ approaches $T_{\mathrm N}$ because the DW tension vanishes more rapidly than the ME coefficient: $\sigma\propto(T_{\mathrm N}-T)^{0.92}$ \cite{khokhlov2026larkin}, whereas $\alpha_{zz}\propto(T_{\mathrm N}-T)^{0.4}$ \cite{wiegelmann1994magnetoelectric}.
The expected exponent of $U_{\mathrm j}$ is thus $0.92-0.4=0.52$.
A fit to $U_{\mathrm j}=a(T_{\mathrm N}-T)^{0.52}+U_0$ describes the measured temperature dependence with $U_0=(392\pm40)$~V [Fig.~\ref{fig:experiment_results}(f)], which supports the picture of the jump as an elastic instability of the DW.

\textit{Pinning and persistent states.}
After the voltage was removed, the displaced DW remained in its shifted configuration and returned only when a voltage of opposite polarity was applied.
Structural pinning therefore converts the reversible ME driving force into a persistent change in the AFM domain configuration on the experimental timescale. 

In addition to the main discontinuous jump at $U_\mathrm{j}$ reproduced by the elastic model, the experimental hysteresis loops contain several smaller steps.
We attribute these secondary steps to Barkhausen-like depinning events at local structural inhomogeneities.
This interpretation is supported by the observed local changes in the DW profile, which indicate that different wall segments move between distinct pinning sites (see Supplemental Videos S1 and S2).
The effects of spatially inhomogeneous pinning become more apparent close to the  N\'eel  temperature $T_{\mathrm N}$ \cite{khokhlov2026larkin}, where the reduced DW tension makes the wall more susceptible to local distortions [inset of Fig.~\ref{fig:experiment_results}(f)].
As the temperature approaches $T_{\mathrm N}$, the post-jump profile changes from a tent-like shape with approximately straight wings to a strongly curved profile localized near the tip.
Nevertheless, the post-jump DW position along the line passing through the tip remains nearly independent of temperature, consistent with the model.

\textit{Conclusion.}
We have spatially resolved the hysteretic motion of an individual 180$^\circ$ AFM DW in Cr$_2$O$_3$, whose displacement locally reverses the N\'eel vector.
The wall moves over tens of micrometers, undergoes a discontinuous jump between spatially separated configurations, and remains displaced after the voltage is removed.
In our model, the main jump is a transition between two competing elastic configurations of the DW rather than a conventional defect-induced depinning event.
The magnetic stiffness of the DW gives it a surface tension, so that the wall bends under pressure like an elastic membrane.
Because the ME pressure of the tip is localized, such a membrane has two stable shapes, and switching between them produces the jump and the intrinsic displacement hysteresis.
Structural pinning, represented phenomenologically by a dry-friction threshold, is additionally required to reproduce the measured loop width and the retention of the displaced state at zero voltage.
The same framework may also describe electrically driven DW jumps previously observed in ferrimagnetic iron garnets \cite{khokhlov2017electric}, since their DW mechanics can, on the relevant length scales, be approximated by the elastic-interface description used for ferromagnetic DWs \cite{Lemerle_PRL1998}.
These results establish that an individual magnetic DW under a localized driving force behaves as a bistable elastic object whose hysteretic switching is governed jointly by intrinsic wall mechanics and structural pinning.


\section*{Acknowledgments}
The authors are grateful to Dr.~A.~M. Kalashnikova for fruitful discussions and to Dr.~K. Saeedi Ilkhchy and \fbox{C. Berkhout} for technical support.
The work was supported by the European Research Council (ERC) under Grant Agreement No.~101054664 (SPARTACUS) and by the research program ``Materials for the Quantum Age'' (QuMat).

\section*{Conflict of Interest Statement}
The authors have no conflicts to disclose.

The authors declare that this work resulted from a peer-to-peer scientific collaboration among the authors.
The listed affiliations indicate the authors' institutional addresses (as linked to their ORCID identifiers) and should not be interpreted as a formal collaboration agreement between the institutions.

\section*{Author contributions}
All authors contributed to the discussion of the results. 
\textbf{N.E.Kh.}: Conceptualization (experiment); Investigation (experiment); Methodology (experiment); Data Curation; Visualization; Writing -- original draft (equal); Writing -- review and editing (equal).
\textbf{A.G.B.}: Investigation and Formal Analysis (theory); Writing -- original draft (equal); Writing -- review and editing (equal).
\textbf{T.T.G.}: Investigation and Formal Analysis (experiment); Software (extraction of DW profiles from SHG images); Writing -- original draft (equal).
\textbf{A.K.Z.}: Conceptualization and Methodology (theory).
\textbf{S.A.}: Conceptualization and Methodology (theory); Writing -- original draft (equal).
\textbf{A.V.K.}: Conceptualization; Supervision; Writing -- review and editing (equal); Project Administration.

\appendix

\setcounter{secnumdepth}{1}
\renewcommand{\thesection}{\Alph{section}}
\setcounter{figure}{0} \renewcommand{\thefigure}{A\arabic{figure}} \def\theHfigure{A\arabic{figure}}
\renewcommand{\theequation}{\thesection\arabic{equation}}

\setcounter{figure}{0}
\setcounter{equation}{0}

\section{Symmetry of AFM domain wall motion}\label{appendix:symmetryDWmotion}

The absence of detectable DW displacement at $B=0$ indicates that the observed motion requires the combined electric and magnetic fields.
For bulk linear ME coupling, the free-energy density contains the term $w_{\mathrm{ME}}=-\alpha_{ij}E_iH_j$.
Because the ME tensor $\alpha_{ij}$ changes sign between the two time-reversed AFM domains, the applied fields create an energy-density difference across the DW and the pressure $p=-2\alpha_{zz}E_zH_z$ \cite{Parthasarathy_PRApp2019}.
Reversing either field therefore reverses the favored domain.

Nevertheless, a field reversal alone does not exclude every wall-localized mechanism.
The reduced symmetry and nonuniform magnetic structure of an AFM DW may permit a localized effective ME polarization \cite{Papanicolaou_PRB1995,pyatakov2009flexomagnetoelectric, khomskii2021multiferroics}.
Because such a response may itself depend on the magnetic field, its force could also reverse when the field is reversed, $B\rightarrow-B$.
A direct tip--wall interaction, however, would generally preserve its attractive or repulsive character when the tip is moved to the opposite side of the wall at fixed field polarities.

\begin{figure}
\includegraphics[width=1\columnwidth]{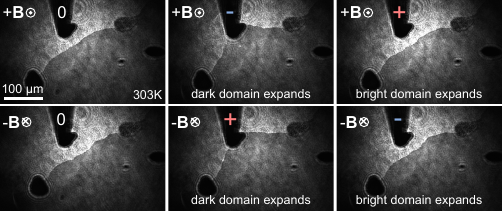}
\caption{
Symmetry of the voltage-induced AFM DW motion with the tip positioned within the bright domain.
Top row (from left to right): $B_z>0$ at $U=0$, $-600$, and $+700$~V.
Bottom row (from left to right): $B_z<0$ at $U=0$, $+600$, and $-700$~V.
The direction of DW motion follows the sign of $UB_z$.
The sign of $UB_z$ is used here as the experimentally controlled proxy for the sign of the relevant dot product $\mathbf{E}\cdot\mathbf{B}$.
The sample temperature was $T=303$~K. Scale bar, 100~$\mu$m.
The tip was damaged by a short circuit after the measurements presented in the main text and before the measurements shown here.
}
\label{fig:Apdx_sameOrien_minusB}
\centering
\end{figure}

We therefore repeated the measurements with the tip positioned within the bright domain [Fig.~\ref{fig:Apdx_sameOrien_minusB}].
For $UB_z<0$, the dark domain expanded, whereas for $UB_z>0$, the bright domain expanded.
Because reversing the tip voltage reverses the electric field $\mathbf{E}$, the product $UB_z$ tracks the sign of the relevant dot product $\mathbf E\cdot\mathbf B$.
Thus, moving the tip to the opposite side of the DW interchanged attraction and repulsion relative to the tip, but did not change which AFM domain was favored for a given sign of $\mathbf{E}\cdot\mathbf{B}$.
Together with the field-reversal measurements, this result identifies bulk linear ME pressure as the dominant driving mechanism.
Although a wall-localized contribution with the same symmetry cannot be excluded, no additional detectable contribution with a distinct spatial symmetry was observed.

\nocite{Gareeva_JETPletters2021, fang1963}

\bibliography{bibliography}

\end{document}